\pdfoutput=1
\documentclass[aps,pra,twocolumn,superscriptaddress,nofootinbib]{revtex4-2}

\usepackage{amsmath,amssymb,bm}
\usepackage{graphicx}
\usepackage{xcolor}
\usepackage[colorlinks=true,allcolors=blue!60!black]{hyperref}

\newcommand{\Hc}{H_{c}}
\newcommand{\HD}{H_{D}}
\newcommand{\cE}{\mathcal{E}}
\newcommand{\cL}{\mathcal{L}}
\newcommand{\cF}{\mathcal{F}}
\newcommand{\EE}{\mathbb{E}}
\newcommand{\ket}[1]{|#1\rangle}
\newcommand{\bra}[1]{\langle #1|}
\newcommand{\avg}[1]{\langle #1\rangle}
\newcommand{\rhoIs}{\rho_{\rm Is}}
\newcommand{\beff}{\beta_{\rm eff}}
\newcommand{\Tst}{T^{\star}}
\newcommand{\TTr}{T_{\rm Tr}}
\newcommand{\Cov}{{\rm Cov}_K}
\newcommand{\DKL}[2]{D(#1\Vert #2)}

\newtheorem{lemma}{Lemma}

\begin{document}

\title{Hamiltonian-Native Joint-Embedding Predictive Architectures}

\author{Ziqing Guo}
\email{zguo4@lbl.gov}
\email{ziqinguse@gmail.com}
\affiliation{Lawrence Berkeley National Laboratory, Berkeley, California 94720, USA}
\affiliation{Texas Tech University, Lubbock, Texas 79409, USA}
\author{Xiaoyu Huo}
\email{xhuo8989@gmail.com}
\noaffiliation
\author{Ziwen Pan}
\email{ziwen.pan@ttu.edu}
\affiliation{Texas Tech University, Lubbock, Texas 79409, USA}

\date{\today}

\begin{abstract}
Joint-embedding predictive architectures (JEPAs) are energy-based world models whose latent variables encode what the observed context leaves undetermined. Prior quantum approaches sample these latents from variational circuits trained with parameter-shift gradients, which requires a large shot overhead and is limited by barren plateaus. To remove the trained circuit, we propose a Hamiltonian-native scheme in which a classical encoder programs the fields and couplings of a transverse-field Ising Hamiltonian, combined with fixed-schedule quantum evolution. All learning is classical, so that the quantum device is queried only to sample the energy landscape that the model has defined. We quantify the sampler by its divergence from the learned Gibbs prior and derive its short-time behavior, which shows good agreement with our numerical simulations and experimental results on an IBM quantum processor. For a fixed Trotter depth, increasing the ramp time initially cools the sampled distribution quadratically---a quench regime in which the ramp time acts as a temperature knob. Past an optimal ramp time the sampler cools below the temperature of the prior toward a deterministic output, and past a critical time proportional to the depth the Trotter threshold is crossed. On synthetic multimodal contexts, a depth-eight sampler matches an ideal classical Gibbs sampler of the same Hamiltonian with classical training alone.
\end{abstract}

\maketitle

%==========================================================================
\section{Introduction}
%==========================================================================

World models that predict in an abstract representation space, rather than in the space of raw observations, have emerged as a scalable route to autonomous machine intelligence~\cite{LeCun2022,Assran2023,Bardes2024}. A joint-embedding predictive architecture (JEPA) is an energy-based model~\cite{LeCun2006}: a scalar energy measures the incompatibility between the representation $s_x$ of an observed context and the representation $s_y$ of its future, and a latent variable $z$ parametrizes everything about $s_y$ that $s_x$ leaves open, such as the intent of other agents or intrinsic stochasticity. Prediction itself is deterministic. Sampling $z$ is the only generative step, and it must reproduce the correlated, multimodal structure of the plausible futures.

While quantum processors are natural candidates for this step, since every measurement returns a correlated bitstring, existing proposals inherit the cost of variational training. Quantum-JEPA~\cite{QJEPA} samples binary latent actions from a parametrized quantum circuit trained as a Born machine~\cite{Benedetti2019,Liu2018} with finite-shot parameter-shift gradients~\cite{Mitarai2018,Schuld2019}. Every gradient step costs two circuit evaluations per parameter, each averaged over many shots, and the gradients of expressive circuits concentrate exponentially in the number of qubits $n$~\cite{McClean2018,Cerezo2021,Rudolph2024}. This raises the question of whether the latent sampler can be programmed directly by the model's own energy.

\begin{figure}[t]
\includegraphics[width=\columnwidth]{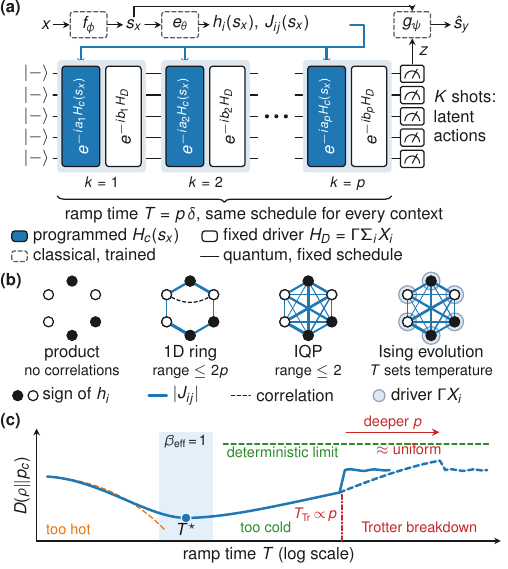}
\caption{Schematic of the Hamiltonian-native JEPA. (a)~A classical encoder $f_\phi$ and Hamiltonian head $e_\theta$ map the context $x$ to fields $h_i(s_x)$ and couplings $J_{ij}(s_x)$, which program every $\Hc$ layer of a Trotterized ramp of total time $T=p\delta$. The $K$ measured bitstrings $z$ are passed, together with $s_x$, to the predictor $g_\psi$. (b)~The four fixed sampling unitaries, drawn as the graphs they couple, with the range of their connected correlations. (c)~Sketch of the three regimes of the Ising-evolution sampler established in Fig.~\ref{fig:overview}; beyond $\TTr$ the divergence returns to a plateau close to its value for uniform bitstrings.}
\label{fig:concept}
\end{figure}

In this work, we remove the trained circuit. We show that the latent-action energy of a JEPA with binary latents is, at second order of its Walsh expansion, an Ising Hamiltonian whose fields and couplings are functions of the context. A classical encoder therefore maps $s_x$ onto the parameters of a transverse-field Ising Hamiltonian,
\begin{equation}
H(s_x)=\underbrace{\sum_i h_i(s_x)Z_i+\sum_{i<j}J_{ij}(s_x)Z_iZ_j}_{\Hc(s_x)}
+\underbrace{\Gamma\sum_iX_i}_{\HD},
\label{eq:H}
\end{equation}
with $X_i,Z_i$ Pauli operators on qubit $i$, and latents are the bitstrings measured after fixed-schedule evolution under $H(s_x)$, as shown in Fig.~\ref{fig:concept}. We call this construction Hamiltonian-native JEPA (HN-JEPA). Given a fixed circuit depth, our findings show that increasing the ramp time initially cools the sampled distribution toward the learned prior, in a quench regime that we characterize analytically. However, beyond an optimal ramp time the sampler cools below the temperature of the prior, reducing the diversity of the proposals, and beyond a threshold set by the depth the Trotter threshold is crossed. We provide both analytical and numerical insights to determine the ramp time and the minimal depth that reproduce the learned prior, and we test them in an experiment on a superconducting processor. Our results restore, at the level of quantum hardware, the original identity between energy-based learning and statistical mechanics~\cite{Hopfield1982,Ackley1985}.

%--------------------------------------------------------------------------
%--------------------------------------------------------------------------

%==========================================================================
\section{Overview}
\label{sec:overview}
%==========================================================================

We utilize the learned Hamiltonian itself to drive the sampler. As shown in Fig.~\ref{fig:concept}(a), the register of $n$ qubits is initialized in the ground state of the driver $\HD$ and evolved through $p$ Trotter steps of a linear ramp from $\HD$ to $\Hc(s_x)$, of total time $T$, after which all qubits are measured. The schedule is fixed once for all contexts; the context enters only through $(h,J)$. We measure energies in units of the temperature of the learned prior, so that the target distribution is the Gibbs state $p_c(z|s_x)\propto e^{-\Hc(z)}$, and we quantify the sampler by the relative entropy $\DKL{\rhoIs}{p_c}$ between the sampled distribution $\rhoIs$ and this target, together with the effective inverse temperature $\beff$ of the Gibbs state of $\Hc$ that has the same mean energy as $\rhoIs$.

\begin{figure}[t]
\includegraphics[width=\columnwidth]{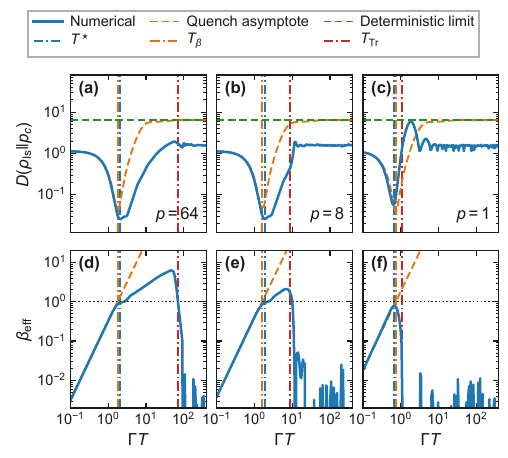}
\caption{Divergence from the learned prior and effective inverse temperature as functions of the ramp time. (a)--(c)~$\DKL{\rhoIs}{p_c}$ and (d)--(f)~$\beff$ for Trotter depths $p=64$, $8$, and $1$. The blue lines represent numerical results. The orange dashed lines correspond to the quench results of Eq.~\eqref{eq:quenchgibbs} in (a)--(c) and Eq.~\eqref{eq:beffquench} in (d)--(f), and the green dashed lines to the deterministic limit $-\ln p_c(z_0)$. The blue, orange, and red dash-dotted lines indicate the positions of $\Tst$ (numerical minimum), $T_\beta$ [Eq.~\eqref{eq:Tbeta}], and $\TTr$ [Eq.~\eqref{eq:TTr}], respectively; the dotted lines mark the target $\beff=1$. The Hamiltonian is the one learned for a representative synthetic context with $n=12$ (Appendix~\ref{app:numerics}), for which $\lambda=0.83\,\Gamma$ and $\kappa=1.84$.}
\label{fig:overview}
\end{figure}

For the evolution shown in Fig.~\ref{fig:concept}, the divergence initially decreases and then increases with the ramp time $T$, as illustrated by the blue curves in Fig.~\ref{fig:overview}. The initial decrease in the small-$T$ quench regime is well captured by a second-order expansion (Lemma~\ref{lem:quench}, orange curves): the sampled distribution is a high-temperature Gibbs state whose inverse temperature grows as $\beta_T\simeq\Gamma T^2/6$. The sampler is closest to the target when $\beff$ reaches one, which the expansion places at
\begin{equation}
T_\beta\simeq\sqrt{\frac{6}{\kappa\,\Gamma}}\, ,
\label{eq:Tbeta_overview}
\end{equation}
as indicated by the orange dash-dotted lines in Fig.~\ref{fig:overview}, where $\kappa\in[1,2]$ is a Hamiltonian-dependent parameter defined in Sec.~\ref{sec:quench}. The minimum of the divergence coincides with $\beff=1$ because the sampled distribution remains close to a Gibbs state of $\Hc$ along the ramp, so that matching its temperature to that of the prior matches the distribution.

When the ramp time exceeds $\Tst$, the sampler continues to cool, $\beff>1$, and the divergence rises toward the deterministic limit $-\ln p_c(z_0)$ in which every shot returns the ground state $z_0$ of $\Hc$ (green dashed lines). Whereas quantum annealing seeks this limit, a prior over futures requires diversity, so that the optimum lies at a finite ramp time. Finally, at fixed depth the Trotter step $\delta=T/p$ grows with $T$, and the product formula ceases to follow the ramp at
\begin{equation}
\TTr\sim\frac{p}{\sqrt{\Gamma\lambda}}\, ,
\label{eq:TTr_overview}
\end{equation}
as indicated by the red dash-dotted lines in Fig.~\ref{fig:overview}, where $\lambda$ is the root-mean-square local field of $\Hc$. Beyond $\TTr$ the Trotter step exceeds the inverse local energy scale, the evolution departs from the ramp, and the output returns toward uniformly distributed bitstrings.

For small depth with $\TTr\lesssim T_\beta$ [Fig.~\ref{fig:overview}(c)(f)], cooling and the Trotter threshold compete, and the minimum of the divergence is reached near $\TTr$, which reflects the balance between the two. The depth at which the two times separate follows from $\TTr>\Tst$,
\begin{equation}
p_{\min}\sim\Tst\sqrt{\Gamma\lambda}\, ,
\label{eq:pmin_overview}
\end{equation}
which is independent of $n$ for bounded local fields and amounts to a few layers for the Hamiltonians studied here.

%--------------------------------------------------------------------------
%--------------------------------------------------------------------------

%==========================================================================
\section{Set-up}
\label{sec:setup}
%==========================================================================

\subsection{Energy-based formulation}

Let $s_x=f_\phi(x)$ and $s_y=f_{\bar\phi}(y)$ denote context and target representations, with $\bar\phi$ an exponential moving average of $\phi$ that prevents representational collapse~\cite{Assran2023,Bardes2024}. A predictor $g_\psi$ maps the context and an $n$-bit latent $z\in\{-1,+1\}^n$ to a predicted representation, which defines the energy
\begin{equation}
E(s_x,s_y,z)=\bigl\|s_y-g_\psi(s_x,z)\bigr\|^2 .
\label{eq:E}
\end{equation}
For a conditional prior $p(z|s_x)$, the compatibility of a context with a future is given by the free energy
\begin{equation}
F_\beta(s_x,s_y)=-\frac{1}{\beta}\ln\sum_z p(z|s_x)\,e^{-\beta E(s_x,s_y,z)},
\label{eq:F}
\end{equation}
which reduces to $\min_zE$ on the support of $p$ as $\beta\to\infty$~\cite{LeCun2006}. The finite capacity of $z$ is the information bottleneck that prevents the latent from trivially encoding $s_y$~\cite{LeCun2022}. Inferring $z$ from an observed pair $(s_x,s_y)$ is a classical computation. Sampling $z$ when the future is unknown is the task we delegate to quantum dynamics: in planning, $K$ sampled latents yield $K$ candidate futures $g_\psi(s_x,z_k)$, over which the agent minimizes a task cost.

\subsection{From latent energy to Hamiltonian}

The correspondence is exact in the simplest case. For a predictor affine in the latent, $g_\psi=g_0(s_x)+\sum_iz_iu_i(s_x)$, Eq.~\eqref{eq:E} is identically two-body,
\begin{equation}
E=E_0+\sum_i\tilde h_iz_i+\sum_{i<j}\tilde J_{ij}z_iz_j,\qquad \tilde J_{ij}=2\,u_i\!\cdot\!u_j ,
\label{eq:affine}
\end{equation}
with $\tilde h_i=-2\,u_i\!\cdot\!(s_y-g_0)$ and $E_0$ independent of $z$. Latent bits interact whenever their effects on the prediction overlap, through Hopfield-like Gram-matrix couplings~\cite{Hopfield1982} fixed by the context alone, while the future enters only as a field.

For the more general case, a nonlinear predictor and the average over unobserved futures generate higher-order terms. For an observed pair, the latent posterior is $q(z|s_x,s_y)\propto p(z|s_x)e^{-\beta E}$. The prior that minimizes the expected relative entropy to this posterior is its average over the futures compatible with the context,
\begin{equation}
p^\star(z|s_x)=\EE_{s_y|s_x}\bigl[q(z|s_x,s_y)\bigr]\equiv e^{-\cE(z|s_x)},
\label{eq:pstar}
\end{equation}
which defines the effective latent energy $\cE$. Like any real function on the hypercube, $\cE$ has a unique Walsh expansion~\cite{ODonnell2014},
\begin{equation}
\cE(z|s_x)=\sum_{S\subseteq\{1,\dots,n\}}K_S(s_x)\,z_S ,\qquad z_S\equiv\prod_{i\in S}z_i .
\label{eq:walsh}
\end{equation}
Truncating at $|S|\le2$, identifying $h_i\equiv K_{\{i\}}$ and $J_{ij}\equiv K_{\{i,j\}}$, and promoting $z_i\to Z_i$ yields the classical part $\Hc(s_x)$ of Eq.~\eqref{eq:H}, whose Gibbs state has populations $p_c(z|s_x)\propto e^{-\Hc(z)}$. The pairwise family is the maximum-entropy distribution compatible with the one- and two-point functions of $p^\star$~\cite{Jaynes1957,Schneidman2006}, i.e., a Boltzmann machine~\cite{Ackley1985} conditioned on the context. The fields $h_i$ bias individual latent bits; the couplings $J_{ij}$ encode which latent actions co-occur.

The driver $\HD$ supplies the quantum fluctuations that explore this landscape. The sign of $\Gamma$ is a gauge choice: conjugation by $Z_i$ reverses it on qubit $i$ while leaving $\Hc$ and all computational-basis statistics invariant. We take $\Gamma>0$, set $\hbar=1$, and express times in units of $1/\Gamma$.

\subsection{Classical training}

The parameters $(h,J)$ are learned. An amortized posterior encoder $z^\star=\mathrm{sgn}\,r_\omega(s_x,s_y)$, trained with a straight-through estimator~\cite{Bengio2013} as in latent-action world models~\cite{Bruce2024}, supplies posterior samples, and the Hamiltonian head $(h,J)=e_\theta(s_x)$ is fitted to them by conditional pseudolikelihood~\cite{Besag1975},
\begin{equation}
\cL_{\rm PL}=-\EE\sum_{i=1}^n\ln\sigma\Bigl(-2z_i^\star\Bigl[h_i+\sum_{j\ne i}J_{ij}z_j^\star\Bigr]\Bigr),
\label{eq:PL}
\end{equation}
where $\sigma(u)=1/(1+e^{-u})$ and each term is the exact conditional $p_c(z_i|z_{\setminus i})$. Equation~\eqref{eq:PL} costs $O(n^2)$ per example and is a consistent estimator of the pairwise model~\cite{Ravikumar2010,Aurell2012}. It is convex in $(h,J)$; nonconvexity enters only through the classical network $e_\theta$. Guided by Eq.~\eqref{eq:affine}, the head outputs a field and a vector $u_i\in\mathbb R^r$ per qubit and sets $J_{ij}=J_{\max}\tanh(u_i\!\cdot\!u_j)$ on the edges of a chosen graph $G$. The full objective is $\cL=\EE[E(s_x,s_y,z^\star)]+\lambda_{\rm PL}\cL_{\rm PL}$.

Training is entirely classical. For comparison, a parameter-shift Born machine with $P$ parameters, $M$ shots per expectation value, and $N_{\rm it}$ iterations consumes
\begin{equation}
N_{\rm PS}=2PMN_{\rm it}
\label{eq:shots}
\end{equation}
training shots, which is $2\times10^9$ for the representative values $P\sim10^2$, $M\sim10^3$, and $N_{\rm it}\sim10^4$, while gradient concentration forces $M$ to grow exponentially with $n$~\cite{McClean2018,Rudolph2024}. For HN-JEPA the training cost is zero at any $n$, and the loss landscape is that of a logistic regression rather than that of a random circuit. The hardware budget is the $K$ inference shots per planning step, which is irreducible for any sampler.

\subsection{Fixed-schedule samplers}

At deployment the device prepares $V_A(h,J)\ket{\psi_0}$ and is measured in the computational basis,
\begin{equation}
\rho_A(z|s_x)=\bigl|\bra{z}V_A\bigl(h(s_x),J(s_x)\bigr)\ket{\psi_0}\bigr|^2 .
\label{eq:born}
\end{equation}
We consider four ans\"atze of increasing correlation range [Fig.~\ref{fig:concept}(b)].

(i)~\emph{Product.} With $J=0$, single-qubit rotations reproduce the mean-field marginals $\avg{Z_i}=-\tanh h_i$. All connected correlators vanish; this is the uncorrelated control.

(ii)~\emph{1D ring.} Couplings are restricted to $J_{i,i+1}$ on a ring and Eq.~\eqref{eq:H} is evolved with the schedule of (iv). The depth is independent of $n$ and native to planar hardware.

(iii)~\emph{IQP.} Here $V_{\rm IQP}=\mathsf H^{\otimes n}e^{-i\tau\Hc}\mathsf H^{\otimes n}$ acts on $\ket{0}^{\otimes n}$, with $\mathsf H$ the Hadamard gate and $\tau$ a fixed scale. All gates commute~\cite{Shepherd2009}, and sampling is classically hard under plausible complexity assumptions~\cite{Bremner2011,Bremner2016}.

(iv)~\emph{Ising evolution.} Starting from the ground state $\ket{\psi_0}=\ket{-}^{\otimes n}$ of $\HD$,
\begin{equation}
V_{\rm Is}=\prod_{k=1}^{p}e^{-ib_k\HD}\,e^{-ia_k\Hc(s_x)},\qquad a_k=\frac{(2k-1)\,\delta}{2p},
\label{eq:trotter}
\end{equation}
with $b_k=\delta-a_k$ and the $k=1$ factor acting first, is a Trotterized linear ramp of total time $T=p\delta$. It has the form of a quantum approximate optimization circuit~\cite{Farhi2014,Zhou2020} with frozen angles and an encoder-supplied cost Hamiltonian, and for $p\to\infty$ it becomes quantum annealing~\cite{Kadowaki1998,Farhi2001}. At finite $T$, diabatic transitions populate excited states, and the output of annealers is empirically close to a Boltzmann distribution at an effective temperature~\cite{Amin2015,Benedetti2016}. The following sections make this statement quantitative for the sampler $\rhoIs\equiv\rho_{\rm Is}(z|s_x)$.

In all cases the samples are proposals. Each $z_k$ is rescored classically through $g_\psi$ and the task cost, as in sampling-based model-predictive control, so the sampler must place weight on the low-energy manifold and cover its modes.

%==========================================================================
\section{Quench regime}
\label{sec:quench}
%==========================================================================

The short-time dynamics can be calculated analytically in the limit $T\to0$, which allows us to characterize the initial cooling of the sampled distribution.

\begin{lemma}
\label{lem:quench}
Let $\Hc=\sum_SK_SZ_S$ be any diagonal Hamiltonian, with $Z_S\equiv\prod_{i\in S}Z_i$, and let $\ket{\psi_0}$ be the ground state of $\HD$. For the schedule of Eq.~\eqref{eq:trotter}, the sampled distribution is
\begin{equation}
\rhoIs(z)=2^{-n}\Bigl[1-\beta_T\sum_{S\neq\emptyset}|S|\,K_S\,z_S\Bigr]+O(T^3),
\label{eq:lemma}
\end{equation}
with
\begin{equation}
\beta_T=\frac{\Gamma T^2}{6}\,\frac{(p+1)(p^2+p+1)}{p^3}\, .
\label{eq:betaT}
\end{equation}
\end{lemma}

The proof is provided in Appendix~\ref{app:lemma}. Equation~\eqref{eq:lemma} has a transparent interpretation. To the same order, it coincides with a Gibbs state,
\begin{equation}
\rhoIs(z)\simeq\frac{e^{-\beta_T\tilde H_c(z)}}{\tilde{\mathcal Z}},\qquad \tilde H_c=\sum_S|S|\,K_SZ_S ,
\label{eq:quenchgibbs}
\end{equation}
at inverse temperature $\beta_T$, which grows quadratically with the ramp time and approaches $\Gamma T^2/6$ for $p\gg1$. The Hamiltonian $\tilde H_c$ differs from $\Hc$ by the weight $|S|$ of each term: a correlation among $|S|$ bits is mediated by $|S|$ spin flips, each of which costs an energy $2\Gamma$ under the driver. For the Ising Hamiltonian of Eq.~\eqref{eq:H}, $\tilde H_c=\sum_ih_iZ_i+2\sum_{i<j}J_{ij}Z_iZ_j$: in the quench regime the sampler is a Boltzmann machine whose couplings are doubled relative to its fields, $\avg{Z_i}\simeq-\beta_Th_i$ and $\avg{Z_iZ_j}_c\simeq-2\beta_TJ_{ij}$.

\begin{figure}[t]
\includegraphics[width=\columnwidth]{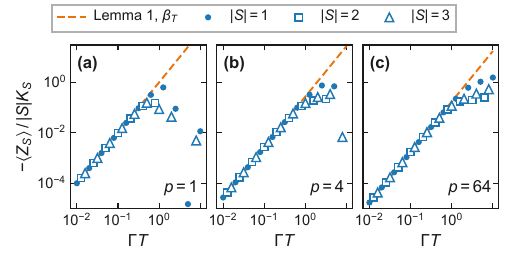}
\caption{Check of Lemma~\ref{lem:quench}. Normalized Walsh moments $-\avg{Z_S}/(|S|K_S)$ of the sampled distribution as a function of the ramp time for (a)~$p=1$, (b)~$p=4$, and (c)~$p=64$. Symbols represent numerical results for the largest field ($|S|=1$), the largest coupling ($|S|=2$), and a three-body term $K_S=0.4$ added to the Hamiltonian of Fig.~\ref{fig:overview} ($|S|=3$). The orange dashed lines correspond to $\beta_T$ of Eq.~\eqref{eq:betaT}.}
\label{fig:quench}
\end{figure}

As illustrated by the symbols in Fig.~\ref{fig:quench}, the numerical Walsh moments $\avg{Z_S}$ of the sampled distribution, normalized by $|S|K_S$, collapse onto $\beta_T$ for one-, two-, and three-body terms. Notably, this agreement holds across depths, from a single layer to the continuous-ramp limit, as demonstrated in the three subplots of Fig.~\ref{fig:quench}, because the depth enters only through the prefactor of Eq.~\eqref{eq:betaT}. The expansion holds as long as $T\max(\Gamma,\lambda)\ll1$.

The effective inverse temperature follows from matching the mean energy of Eq.~\eqref{eq:lemma} to that of a Gibbs state of $\Hc$ at high temperature,
\begin{equation}
\beff\simeq\kappa\,\beta_T,\qquad \kappa=\frac{\sum_S|S|K_S^2}{\sum_SK_S^2}\, ,
\label{eq:beffquench}
\end{equation}
so that $\kappa=1$ for a pure-field Hamiltonian and $\kappa=2$ for a pure-coupling one. The quench estimate of the ramp time at which the sampler reaches the target temperature, $\beff=1$, is therefore
\begin{equation}
T_\beta\approx\sqrt{\frac{6}{\kappa\,\Gamma}\,\frac{p^3}{(p+1)(p^2+p+1)}}\, ,
\label{eq:Tbeta}
\end{equation}
which reduces to Eq.~\eqref{eq:Tbeta_overview} for $p\gg1$. Since $T_\beta\Gamma$ is of order one, Eq.~\eqref{eq:Tbeta} extrapolates the expansion to the edge of its validity. It nevertheless locates the numerical optimum in Fig.~\ref{fig:overview}, because the cooling up to $\beff\approx1$ is dominated by the second-order processes of Lemma~\ref{lem:quench}. For stronger local fields, higher-order processes slow the cooling, $\beff$ grows more slowly than $T^2$ [Fig.~\ref{fig:overview}(d)], and $T_\beta$ becomes a lower estimate of $\Tst$.

%--------------------------------------------------------------------------
%--------------------------------------------------------------------------

%==========================================================================
\section{Cooling and Trotter threshold}
\label{sec:cooling}
%==========================================================================

Beyond the quench regime the sampler keeps cooling. The mean energy $\avg{\Hc}$ decreases with $T$ as the ramp becomes more adiabatic, and $\beff$ increases accordingly, as shown in Fig.~\ref{fig:overview}(d). The ramp time therefore acts as a temperature knob. The divergence from the target is minimal where $\beff\approx1$, because the diabatic transitions of a finite-time ramp populate the excited states of $\Hc$ with nearly Boltzmann weights~\cite{Amin2015,Benedetti2016}: the sampled distribution stays close to a Gibbs state of $\Hc$, and its temperature is the only parameter left to match.

For slow ramps the sampler approaches the ground state $z_0$ of $\Hc$ and the divergence approaches
\begin{equation}
\DKL{\rhoIs}{p_c}\;\to\;-\ln p_c(z_0)\, ,
\label{eq:det}
\end{equation}
shown by the green dashed lines in Fig.~\ref{fig:overview}. Because the samples are proposals over possible futures, the diversity of the sampler matters as much as its energy, and the useful regime lies between the uniform and the deterministic limits.

The product formula sets the second characteristic time. The leading error of one step of Eq.~\eqref{eq:trotter} is the commutator $a_kb_k[\HD,\Hc]/2$, whose strength per qubit is of order $\delta^2\Gamma\lambda$, where
\begin{equation}
\lambda^2=\frac1n\sum_i\Bigl(h_i^2+\sum_{j\neq i}J_{ij}^2\Bigr)
\label{eq:lambda}
\end{equation}
is the mean-square local field of $\Hc$. The expansion in the step ceases to converge when this strength is of order one, which gives the threshold
\begin{equation}
\TTr\approx\frac{p}{\sqrt{\Gamma\lambda}}\, .
\label{eq:TTr}
\end{equation}
The transition is sharp, in line with the Trotter threshold of digital quantum simulation~\cite{Heyl2019}. As shown in Appendix~\ref{app:trotter}, the numerically determined threshold follows the scaling of Eq.~\eqref{eq:TTr} over a wide range of local fields. Beyond $\TTr$ the stroboscopic evolution is likely chaotic and heats the register~\cite{Heyl2019}, which explains why the divergence returns to a value close to that of the uniform distribution [Fig.~\ref{fig:overview}(a)--(c)].

Combining Eq.~\eqref{eq:Tbeta} with Eq.~\eqref{eq:TTr}, the target temperature is reached before the threshold if
\begin{equation}
p\;>\;p_{\min}\approx\Tst\sqrt{\Gamma\lambda}\, .
\label{eq:pmin}
\end{equation}
When the depth is smaller, cooling and the Trotter threshold compete, as in Fig.~\ref{fig:overview}(c)(f) for a single layer: the largest $\beff$ is then attained near $\TTr$, where the gain from a slower ramp is balanced by the Trotter error. This corresponds to the recommended ramp time under a limited gate budget. Since Eq.~\eqref{eq:pmin} depends on the size only through the local field $\lambda$, a few layers suffice at any size.

Finally, the range of the sampled correlations is set by the depth. Each Trotter step extends the support of a Heisenberg-evolved $Z_i$ by one edge of the coupling graph, so that connected correlators vanish beyond graph distance $2p$, the discrete counterpart of a Lieb-Robinson light cone~\cite{Lieb1972}; see Fig.~\ref{fig:iqp}(c).

%==========================================================================
\section{Commuting sampler}
\label{sec:iqp}
%==========================================================================

\begin{figure}[t]
\includegraphics[width=\columnwidth]{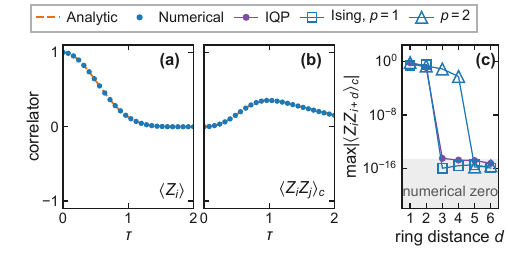}
\caption{Commuting sampler and locality of correlations. (a)~$\avg{Z_i}$ and (b)~connected correlator $\avg{Z_iZ_j}_c$ of the IQP sampler as a function of $\tau$ for the Hamiltonian of Fig.~\ref{fig:overview}, where $i$ is the site of the largest field and $j$ its most strongly coupled partner. Blue dots represent numerical results, while orange dashed lines correspond to Eqs.~\eqref{eq:iqp} and~\eqref{eq:iqp2}. (c)~Largest connected correlator at ring distance $d$ for a random ring Hamiltonian with $n=12$: IQP at $\tau=0.5$ (purple) and Ising evolution with $p=1$ and $p=2$ at $\Gamma T=1.5p$ (blue). Correlators beyond $d=2$ (IQP) and $d=2p$ (Ising evolution) vanish to machine precision (shaded region).}
\label{fig:iqp}
\end{figure}

For the IQP sampler the low-order moments take closed forms even though sampling is hard. The first moment is given by
\begin{equation}
\avg{Z_i}_{\rm IQP}=\cos(2\tau h_i)\prod_{j\ne i}\cos(2\tau J_{ij}) ,
\label{eq:iqp}
\end{equation}
and the two-point function by
\begin{equation}
\avg{Z_iZ_j}_{\rm IQP}=\frac12\sum_{s=\pm}c(h_i+sh_j)\prod_{k\ne i,j}c(J_{ik}+sJ_{jk}) ,
\label{eq:iqp2}
\end{equation}
with $c(x)\equiv\cos(2\tau x)$, as derived in Appendix~\ref{app:iqp}. Both agree with the numerical results to machine precision, as shown in Fig.~\ref{fig:iqp}(a)(b). It follows from Eqs.~\eqref{eq:iqp} and~\eqref{eq:iqp2} that the connected correlator $\avg{Z_iZ_j}_c$ vanishes unless $i$ and $j$ are adjacent or share a neighbor: the correlation structure of the bitstrings is dictated by the topology of $J(s_x)$, as confirmed in Fig.~\ref{fig:iqp}(c).

Equation~\eqref{eq:iqp} is even in $h_i$, so that the sign of $\avg{Z_i}$ is set by the magnitudes of $h_i$ and $J_{ij}$ rather than by the sign of the field. Because low-weight correlators are classically computable~\cite{VandenNest2011,Recio2025}, the head of the IQP sampler is therefore trained by matching Eqs.~\eqref{eq:iqp} and~\eqref{eq:iqp2} to the posterior moments, again classically.

%--------------------------------------------------------------------------
%--------------------------------------------------------------------------

%==========================================================================
\section{Sampling benchmark}
\label{sec:benchmark}
%==========================================================================

We now test the complete pipeline, from multimodal futures to sampled latent actions, on synthetic contexts for which every quantity can be computed exactly. Each context has an affine predictor with random directions $u_i\in\mathbb R^3$ and $M=4$ equally likely futures, each generated by a planted latent $\xi^{(m)}$; the posterior mixture $p^\star$ of Eq.~\eqref{eq:pstar} is then multimodal and contains interactions of all orders. The Hamiltonian $(h,J)$ is obtained by minimizing Eq.~\eqref{eq:PL} over $p^\star$, and the samplers of Sec.~\ref{sec:setup} are evaluated exactly by enumerating all $2^n$ bitstrings for $n=12$. Details are given in Appendix~\ref{app:numerics}.

We report three diagnostics. (a)~The correlation error $\epsilon_C=\|C^{\rm samp}-C^{\star}\|_F/\|C^{\star}\|_F$, where $C_{ij}=\avg{z_iz_j}-\avg{z_i}\avg{z_j}$ for $i<j$ and $C^{\star}$ is computed from $p^\star$. (b)~The mode coverage $\Cov$, the expected fraction of the planted latents that lie within Hamming distance one of at least one of $K$ samples. (c)~The best-of-$K$ prediction energy $E_K=\avg{\min_{k\le K}E(s_x,s_y,z_k)}$, averaged over futures.

\begin{figure}[t]
\includegraphics[width=\columnwidth]{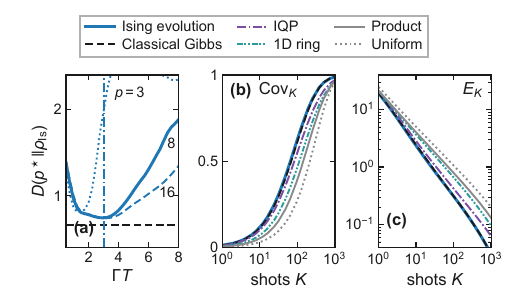}
\caption{Sampling benchmark on synthetic multimodal contexts with $n=12$ latent bits and $M=4$ futures. (a)~Divergence $\DKL{p^\star}{\rhoIs}$ as a function of the ramp time, averaged over $16$ calibration contexts, for $p=3$ (dotted), $p=8$ (solid), and $p=16$ (dashed). The black dashed line is the classical Gibbs sampler of the same $\Hc$ and the dash-dotted line the calibrated ramp time $\Gamma T=3$. (b)~Mode coverage $\Cov$ and (c)~best-of-$K$ prediction energy $E_K$ versus the number of shots $K$, averaged over $48$ test contexts. The Ising-evolution ($p=8$) and classical Gibbs curves coincide within the line width.}
\label{fig:bench}
\end{figure}

The ramp time is fixed once for all contexts. As shown in Fig.~\ref{fig:bench}(a), the divergence $\DKL{p^\star}{\rhoIs}$ averaged over calibration contexts exhibits the minimum anticipated in Sec.~\ref{sec:overview}, where it approaches the value of the classical Gibbs sampler of the same Hamiltonian. The curves for $p=8$ and $p=16$ coincide at the optimum because the Trotter error is negligible once $\Tst<\TTr$, whereas for $p=3$ the threshold precedes the optimum, in agreement with Eq.~\eqref{eq:pmin}. We therefore use $p=8$ and the calibrated ramp time $\Gamma T=3$ in the following.

%--------------------------------------------------------------------------
%--------------------------------------------------------------------------

The results on held-out contexts are shown in Fig.~\ref{fig:bench}(b)(c) and summarized in Table~\ref{tab:summary}. The ordering of the samplers follows the range of the correlations that they can represent. The learned couplings are dense, since any two latent bits whose effects on the prediction overlap interact [Eq.~\eqref{eq:affine}]. The product ansatz is uncorrelated and the ring ansatz is correlated only along the ring, while the moment-matched IQP sampler and Ising evolution capture the long-range structure. In coverage and best-of-$K$ energy, Ising evolution coincides with the classical Gibbs sampler of the same Hamiltonian, because at the calibrated ramp time its output is close to a Gibbs state at the temperature of the prior. The difference from proposals drawn from $p^\star$ itself originates from the pairwise truncation of Eq.~\eqref{eq:walsh}.

%--------------------------------------------------------------------------
\begin{table}[b]
\caption{Sampler comparison on $48$ synthetic contexts with $n=12$ latent bits and $K=64$ shots per context. $N_{\rm train}$: QPU shots consumed in training; $\epsilon_C$: correlation error; $\Cov$: mode coverage; $E_K$: best-of-$K$ prediction energy. Numbers in parentheses are standard errors of the last digits over contexts. The Hamiltonian-native (HN) samplers use $p=8$ and $\Gamma T=3$ (ring, Ising evolution) and $\tau=1$ (IQP). The last row draws proposals from the posterior mixture $p^\star$ and bounds any sampler.}
\label{tab:summary}
\begin{ruledtabular}
\begin{tabular}{lcccc}
Sampler & $N_{\rm train}$ & $\epsilon_C$ & $\Cov$ & $E_K$ \\
\hline
Uniform prior        & 0 & 1         & 0.184     & 1.45(9)  \\
Classical Gibbs      & 0 & 0.08(1)   & 0.48(1)   & 0.46(3)  \\
HN product           & 0 & 1         & 0.28(1)   & 1.10(7)  \\
HN 1D ring           & 0 & 0.92(1)   & 0.35(1)   & 0.93(5)  \\
HN IQP               & 0 & 0.34(1)   & 0.43(2)   & 0.61(3)  \\
HN Ising evolution   & 0 & 0.16(1)   & 0.49(1)   & 0.46(3)  \\
\hline
Posterior $p^\star$  & -- & 0        & 0.60(2)   & 0.129(4) \\
\end{tabular}
\end{ruledtabular}
\end{table}
%--------------------------------------------------------------------------

This agreement is obtained with classical training alone, and every shot of coherent evolution is an independent sample of fixed duration. Multimodal futures produce frustrated couplings and a rugged $\Hc$ whose modes are separated by energy barriers that grow with $n$, a regime in which local classical dynamics slows down. Because training is classical at any $n$, the present construction makes this regime directly accessible to experiment.

%==========================================================================
\section{Noise}
\label{sec:noise}
%==========================================================================

Noise enters only at inference, so that training is free of noise-induced barren plateaus~\cite{Wang2021}. A simple estimate of its effect on the samples is the white-noise model, in which a circuit of $N_g$ two-qubit gates with error rate $\varepsilon$ and fidelity $\cF=(1-\varepsilon)^{N_g}\simeq e^{-\varepsilon N_g}$ outputs
\begin{equation}
\tilde\rho_A(z|s_x)=\cF\rho_A(z|s_x)+(1-\cF)\,2^{-n}.
\label{eq:noise}
\end{equation}
In this model a fraction $\cF$ of the shots retains the full correlation structure and the remainder are uniform proposals, so that noise at most rescales the shot budget, $K\to\cF K$.

\begin{figure}[t]
\includegraphics[width=\columnwidth]{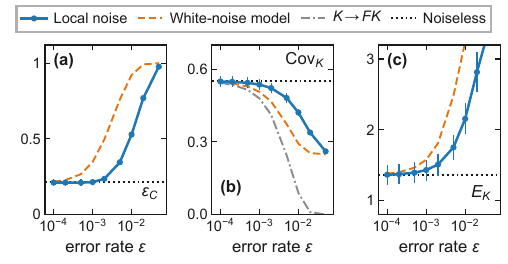}
\caption{Effect of gate noise on the Ising-evolution sampler ($n=8$, $p=8$, $N_g=224$ two-qubit rotations, $K=8$ shots). (a)~Correlation error $\epsilon_C$, (b)~mode coverage $\Cov$, and (c)~best-of-$K$ energy $E_K$ as a function of the two-qubit depolarizing probability $\varepsilon$. Blue dots represent density-matrix simulations with local noise, while orange dashed lines correspond to the white-noise model of Eq.~\eqref{eq:noise}. The gray dash-dotted line in (b) is the rescaled shot budget $K\to\cF K$ and the dotted lines are the noiseless values. Error bars denote the standard error over $24$ contexts.}
\label{fig:noise}
\end{figure}

To test this picture, we simulate the density matrix of the depth-eight sampler for $n=8$ with a two-qubit depolarizing channel of probability $\varepsilon$ after each two-qubit rotation. As shown in Fig.~\ref{fig:noise}, the diagnostics change only gradually and remain far from their values for uniform proposals even when most shots contain a fault, well beyond the prediction of Eq.~\eqref{eq:noise}. The reason is the locality of the errors: a faulty shot differs from an ideal one by a few bit flips and remains in the low-energy neighborhood, instead of being uniformly random. Since the samples are proposals that are rescored classically, such shots remain useful. Equation~\eqref{eq:noise} therefore overestimates the effect of noise, and the experiment of Sec.~\ref{sec:hardware} is well described by the local-noise picture. Independent readout flips of probability $\eta$ attenuate every connected correlator by exactly $(1-2\eta)^2$ and preserve its topology.

%--------------------------------------------------------------------------
%--------------------------------------------------------------------------

%==========================================================================
\section{Experimental results}
\label{sec:hardware}
%==========================================================================

We performed a proof-of-principle experiment on the IBM Quantum Platform, using the 156-qubit Heron processor \texttt{ibm\_pittsburgh}. The all-to-all couplings of the learned Hamiltonians are realized on a line of $n=8$ qubits with an odd-even swap network, in which every Trotter layer consists of $n$ sublayers of nearest-neighbor gates that combine a $ZZ$ rotation with a swap. The raw measured bitstrings are analyzed (Appendix~\ref{app:experiment}).

%--------------------------------------------------------------------------
\begin{figure}[t]
\includegraphics[width=\columnwidth]{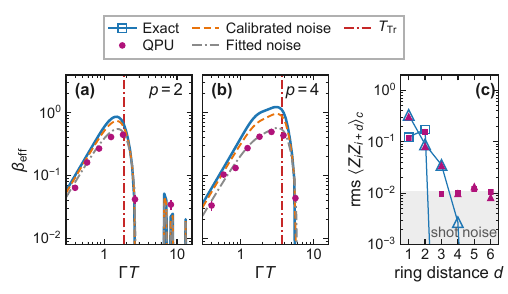}
\caption{Experimental results on \texttt{ibm\_pittsburgh}. (a),(b)~Effective inverse temperature $\beff$ versus the ramp time for the learned all-to-all Hamiltonian of one context with $n=8$ ($\lambda=1.15\,\Gamma$), at depths $p=2$ and $p=4$ ($168$ and $336$ CZ gates). Magenta dots represent the experiment and blue lines the exact evolution. The orange dashed lines correspond to the noise model with calibrated gate and readout errors, and the gray dash-dotted lines to the same model with the error rate fitted on the data of Table~\ref{tab:hardware}. The red dash-dotted lines indicate $\TTr$ of Eq.~\eqref{eq:TTr}. (c)~Root-mean-square connected correlator at ring distance $d$ on a 12-qubit ring native to the device, for $p=1$ (squares) and $p=2$ (triangles) with the Hamiltonian and ramp times of Fig.~\ref{fig:iqp}(c); open symbols are exact and the shaded region lies below the shot noise of $8192$ shots. Error bars denote the bootstrap standard error.}
\label{fig:hardware}
\end{figure}
%--------------------------------------------------------------------------

As shown in Fig.~\ref{fig:hardware}(a)(b), the experimental data (magenta dots) follow the theoretical prediction (blue solid lines): the effective inverse temperature grows with the ramp time, reaches a maximum, and drops at the Trotter threshold of Eq.~\eqref{eq:TTr} (red dash-dotted lines), with a finite reduction attributable to experimental noise. The reduction has a simple origin: gate errors and decoherence inject excitations, which raise the temperature of the sampled distribution while preserving its dependence on the ramp time. The noisy simulation with the calibrated gate and readout errors (orange dashed lines) gives the contribution of the gate errors alone, and a single effective error rate per coupling gate, which also absorbs idle decoherence and coherent errors, reproduces the data (gray dash-dotted lines).

Table~\ref{tab:hardware} compares the diagnostics of Sec.~\ref{sec:benchmark} for eight contexts at the calibrated ramp time. The experimental sampler retains most of the gain of the exact sampler over uniform proposals in both coverage and best-of-$K$ energy, for the reason given in Sec.~\ref{sec:noise}: a faulty shot remains close to an ideal one. Because errors accumulate with the number of gates whereas the exact sampler saturates beyond $p_{\min}$, the experiment performs best at the shallow depth $p=4$, close to the minimal depth of Eq.~\eqref{eq:pmin}.

The data are described by the local-noise model of Sec.~\ref{sec:noise} with a single effective error rate. Adjusting the depolarizing probability per coupling gate to the measured mean energy yields consistent values for the two depths, which shows that the errors act locally and accumulate with the number of gates. With this one parameter the model reproduces the remaining diagnostics of Table~\ref{tab:hardware}, and it predicts the ramp-time dependence of Fig.~\ref{fig:hardware}(a)(b).

%--------------------------------------------------------------------------
\begin{table}[b]
\caption{Experimental sampler comparison on eight synthetic contexts with $n=8$ latent bits, $\Gamma T=3$, and $K=8$ shots per context. $N_{\rm CZ}$: number of CZ gates. Numbers in parentheses are standard errors of the last digits over contexts. The rows labeled ``fit'' are the local-noise model with the depolarizing probability $\varepsilon$ per coupling gate adjusted to the measured mean energy, and hence to $\beff$.}
\label{tab:hardware}
\begin{ruledtabular}
\begin{tabular}{lccccc}
Sampler & $N_{\rm CZ}$ & $\epsilon_C$ & $\Cov$ & $E_K$ & $\beff$ \\
\hline
Uniform prior & -- & 1 & 0.249 & 3.4(4) & 0 \\
\hline
Exact, $p=4$ & -- & 0.32(6) & 0.53(2) & 1.4(2) & 0.93(15) \\
QPU, $p=4$ & 336 & 0.48(5) & 0.44(2) & 1.8(3) & 0.40(6) \\
Fit, $\varepsilon=1.3\%$ & -- & 0.46 & 0.44 & 1.9 & 0.42 \\
\hline
Exact, $p=8$ & -- & 0.22(3) & 0.55(2) & 1.4(3) & 1.09(3) \\
QPU, $p=8$ & 672 & 0.56(3) & 0.41(2) & 2.0(3) & 0.29(3) \\
Fit, $\varepsilon=1.1\%$ & -- & 0.55 & 0.40 & 2.1 & 0.29 \\
\end{tabular}
\end{ruledtabular}
\end{table}
%--------------------------------------------------------------------------

Finally, we test the locality of the sampled correlations on a 12-qubit ring that is native to the heavy-hex lattice of the device. As shown in Fig.~\ref{fig:hardware}(c), the measured correlators follow the exact ones inside the light cone and vanish within the shot noise beyond it, because local errors remain inside the causal cone of the circuit. The topology of the Hamiltonian head can thus be chosen as that of the device, in which case the same model targets planar superconducting lattices, all-to-all trapped-ion couplings~\cite{Monroe2021}, or analog platforms that realize Eq.~\eqref{eq:H} directly, such as flux-qubit annealers~\cite{Johnson2011} and Rydberg arrays~\cite{Ebadi2021}.

%==========================================================================
\section{Conclusion}
%==========================================================================

We propose a protocol in which a classical encoder programs a transverse-field Ising Hamiltonian and fixed-schedule quantum evolution samples the latent actions of a joint-embedding predictive architecture. This approach removes the trained circuit, and with it the training shots and the barren plateaus of variational samplers. The ramp time sets the temperature of the sampled distribution, quadratically at short times, and a depth of a few Trotter layers suffices to reach the temperature of the learned prior within the Trotter threshold. Both features are observed in an experiment on a superconducting processor.

Several extensions are immediate. The construction applies directly to learned world models for multi-agent driving~\cite{Leurent2018} and stochastic video prediction~\cite{Srivastava2015}, where it can be compared with the parameter-shift Born machine of Ref.~\cite{QJEPA}. The terms $K_S$ with $|S|\ge3$ can be included with native multibody interactions, for which Lemma~\ref{lem:quench} already applies. Nonstoquastic drivers access distributions beyond the reach of sign-free Monte Carlo sampling~\cite{Bravyi2008}. Because training is classical at any $n$, coherent sampling of learned Hamiltonians can be tested on analog simulators with hundreds of programmable spins.

\begin{acknowledgments}
This research used resources of the National Energy Research Scientific Computing Center, a DOE Office of Science User Facility supported by the Office of Science of the U.S. Department of Energy under Contract No. DE-AC02-05CH11231 using NERSC award NERSC DDR-ERCAP0035700. We acknowledge the use of IBM Quantum services for this work. The views expressed are those of the authors and do not reflect the official policy or position of IBM or the IBM Quantum team.
\end{acknowledgments}

%==========================================================================
\appendix
%==========================================================================

\section{Proof of Lemma 1}
\label{app:lemma}

Let $O$ be an observable diagonal in the computational basis and $\avg{\cdot}$ the expectation value in $\ket{\psi_0}$. With ${\rm ad}_A(B)\equiv[A,B]$, the Heisenberg-evolved observable under Eq.~\eqref{eq:trotter} reads
\begin{equation}
V_{\rm Is}^\dagger OV_{\rm Is}=\prod_{k=1}^{p}\Bigl(e^{ia_k{\rm ad}_{\Hc}}e^{ib_k{\rm ad}_{\HD}}\Bigr)O ,
\label{eq:heis}
\end{equation}
with the factors ordered from left to right for increasing $k$. We expand Eq.~\eqref{eq:heis} in the angles. Two properties eliminate most terms: $[\Hc,O]=0$, and $\avg{[\HD,A]}=0$ for any operator $A$ because $\ket{\psi_0}$ is an eigenstate of $\HD$. The first-order terms therefore vanish, and at second order the only surviving contributions have $\HD$ acting first on $O$ and $\Hc$ acting last, which requires the $\Hc$ factor of step $k$ to stand to the left of the $\HD$ factor of step $l$, i.e., $k\le l$:
\begin{equation}
\avg{O}_T=\avg{O}_0-c_p\,\avg{[\Hc,[\HD,O]]}+O(T^3),
\label{eq:second}
\end{equation}
where $\avg{O}_0=2^{-n}\sum_zO(z)$ and
\begin{equation}
c_p=\sum_{k\le l}a_kb_l=\frac{T^2}{24}\,\frac{(p+1)(p^2+p+1)}{p^3}\, .
\label{eq:cp}
\end{equation}
Denoting by $E_D$ the ground-state energy of $\HD$, the double commutator is
\begin{equation}
\avg{[\Hc,[\HD,O]]}=2\,{\rm Re}\,\avg{O\,(\HD-E_D)\,\Hc} .
\end{equation}
Since $Z_S\ket{\psi_0}$ flips the $|S|$ qubits of $S$ from $\ket{-}$ to $\ket{+}$, it is an eigenstate of $\HD$ with energy $E_D+2\Gamma|S|$, and $\avg{Z_SZ_{S'}}=\delta_{SS'}$. For $O=Z_S$ and $\Hc=\sum_{S'}K_{S'}Z_{S'}$ we obtain $\avg{[\Hc,[\HD,Z_S]]}=4\Gamma|S|K_S$, hence
\begin{equation}
\avg{Z_S}_T=-4\Gamma c_p\,|S|\,K_S+O(T^3)\qquad(S\neq\emptyset).
\end{equation}
Inserting these moments into $\rhoIs(z)=2^{-n}\sum_S\avg{Z_S}_Tz_S$ yields Eq.~\eqref{eq:lemma} with $\beta_T=4\Gamma c_p$. In the continuous limit, $c_p\to\int_0^Tdt_1\,(1-t_1/T)\int_0^{t_1}dt_2\,t_2/T=T^2/24$.

%==========================================================================
\section{Moments of the commuting sampler}
\label{app:iqp}

The IQP state is $\mathsf H^{\otimes n}e^{-i\tau\Hc}\ket{+}^{\otimes n}$, so that $\avg{Z_i}_{\rm IQP}=\bra{+}^{\otimes n}e^{i\tau\Hc}X_ie^{-i\tau\Hc}\ket{+}^{\otimes n}$. Since $X_i$ anticommutes with every term of $\Hc$ that contains $Z_i$,
\begin{equation}
e^{i\tau\Hc}X_ie^{-i\tau\Hc}=X_i\,e^{-2i\tau A_iZ_i},\qquad A_i=h_i+\sum_{j\ne i}J_{ij}Z_j .
\end{equation}
Taking the expectation value on qubit $i$ gives $\cos(2\tau A_i)$, and averaging over the remaining qubits, which are uniformly distributed in the $Z$ basis, gives Eq.~\eqref{eq:iqp}. For the two-point function, $X_iX_j$ commutes with $Z_iZ_j$, so that $J_{ij}$ drops out, and the same steps lead to the uniform average of $\cos(2\tau A_i')\cos(2\tau A_j')$, with $A_i'=h_i+\sum_{k\ne i,j}J_{ik}Z_k$. Writing the product of cosines as a sum yields Eq.~\eqref{eq:iqp2}. If $i$ and $j$ are at graph distance larger than two, $A_i'$ and $A_j'$ depend on disjoint sets of qubits, the average factorizes, and $\avg{Z_iZ_j}_c=0$.

%==========================================================================
\section{Trotter threshold}
\label{app:trotter}

\begin{figure}[t]
\includegraphics[width=\columnwidth]{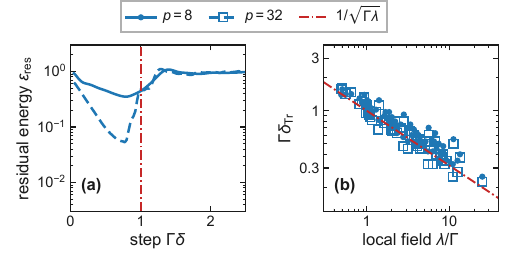}
\caption{Trotter threshold. (a)~Residual energy as a function of the Trotter step for $p=8$ (solid) and $p=32$ (dashed), for a representative context with $n=10$. (b)~Threshold step $\delta_{\rm Tr}$ versus the local field $\lambda$ for $16$ contexts and four rescalings of $\Hc$. The red dash-dotted lines correspond to Eq.~\eqref{eq:TTr}.}
\label{fig:trotter}
\end{figure}

To locate the Trotter threshold we monitor the residual energy $\epsilon_{\rm res}=1-\avg{\Hc}/E_0$, with $E_0$ the ground-state energy of $\Hc$, as a function of the Trotter step $\delta$ at fixed depth. As shown in Fig.~\ref{fig:trotter}(a), the residual energy decreases with $\delta$ until it rises abruptly to its value for scrambled bitstrings. We define the threshold $\delta_{\rm Tr}$ as the first step beyond the minimum at which $\epsilon_{\rm res}>1/2$. In Fig.~\ref{fig:trotter}(b) we collect $\delta_{\rm Tr}$ for the Hamiltonians of $16$ synthetic contexts with $n=10$, each rescaled by the factors $0.5$, $1$, $2$, and $4$ to vary the local field of Eq.~\eqref{eq:lambda}. A power-law fit gives $\delta_{\rm Tr}\propto\lambda^{-0.47}$, in agreement with the exponent $-1/2$ of Eq.~\eqref{eq:TTr}, and a prefactor of $1.1$. The threshold decreases slowly with the depth.

%--------------------------------------------------------------------------
%--------------------------------------------------------------------------

%==========================================================================
\section{Numerical methods}
\label{app:numerics}

All numerical results are exact: distributions over the $2^n$ bitstrings are obtained from state-vector evolution (or density-matrix evolution in Sec.~\ref{sec:noise}), and the diagnostics are evaluated directly from these distributions.

\emph{Synthetic contexts.} A context consists of an affine predictor $g=g_0+\sum_iz_iu_i$ with $u_i\in\mathbb R^r$ drawn from a normal distribution of variance $1/r$ per component, $r=3$, and of $M=4$ equally likely futures $s_y^{(m)}=g_0+\sum_i\xi^{(m)}_iu_i$ generated by uniformly random planted latents $\xi^{(m)}$. The energy of future $m$ is $E_m(z)=\|\sum_i(\xi_i^{(m)}-z_i)u_i\|^2$ and the posterior mixture is $p^\star(z)=M^{-1}\sum_me^{-E_m(z)}/\mathcal Z_m$, i.e., Eq.~\eqref{eq:pstar} with $\beta=1$ and a uniform base measure. Since $r<n$, many latents predict nearly the same future and $p^\star$ is strongly multimodal.

\emph{Training.} The Hamiltonian $(h,J)$ minimizes Eq.~\eqref{eq:PL} with the expectation taken exactly over $p^\star$, which is the limit of infinitely many posterior samples and of a head that is expressive enough to fit each context. For the product and ring ans\"atze the couplings are restricted to the corresponding graph during the fit. For the IQP ansatz, $(h,J)$ minimize the squared deviation of Eqs.~\eqref{eq:iqp} and~\eqref{eq:iqp2} from the moments of $p^\star$ at $\tau=1$.

\emph{Diagnostics.} For a sampler with distribution $\rho$, the coverage is $\Cov=M^{-1}\sum_m[1-(1-q_m)^K]$, where $q_m$ is the weight of $\rho$ within Hamming distance one of $\xi^{(m)}$, and the best-of-$K$ energy follows from the distribution of the minimum of $K$ independent draws of $E_m(z)$. The effective inverse temperature $\beff$ is the inverse temperature of the Gibbs state of $\Hc$ with the mean energy of $\rho$, which is also the minimizer of $\DKL{\rho}{e^{-\beta\Hc}/\mathcal Z}$ over $\beta$.

%==========================================================================
\section{Experiment methods}
\label{app:experiment}

The experiment was run on 17 December 2026 (UTC) on \texttt{ibm\_pittsburgh}, a 156-qubit Heron r3 processor with heavy-hex connectivity and native gates CZ, $\sqrt X$, and $R_Z$, in a single job of $40$ circuits that consumed $48$ s of processor time. Circuits were compiled with Qiskit at the highest optimization level, which selected the physical qubits $127$ to $134$ for the line and a 12-qubit hexagon of the lattice for the ring. The raw measured bitstrings are analyzed.

\emph{Swap network.} On a line, the $n(n-1)/2$ couplings of one Trotter layer are applied by $n$ alternating sublayers of gates ${\rm SWAP}\,e^{-ia_kJ_{ij}Z_iZ_j}$ on neighboring qubits, after which the order of the logical qubits is reversed; the next layer proceeds from the reversed order, and the final permutation is undone in the assignment of the measured bits. After compilation each such gate costs three CZ gates, so that a circuit of depth $p$ contains $84p$ CZ gates and each Trotter layer has a two-qubit depth of $24$ for $n=8$. On the ring, each coupling is a single $ZZ$ rotation (two CZ gates) and the two-qubit depth is four per layer. All circuits were verified against the simulator of Appendix~\ref{app:numerics} before submission.

\emph{Analysis.} Diagnostics are evaluated on the empirical distribution of the $4096$ measured bitstrings of each circuit, and their statistical errors are estimated by bootstrap resampling. In the calibrated noise model, each coupling gate is followed by a two-qubit depolarizing channel of probability $1-(1-\varepsilon_{\rm CZ})^3=3.2\times10^{-3}$ and every bit is flipped at readout with probability $\eta=3.6\times10^{-3}$, where $\varepsilon_{\rm CZ}=1.1\times10^{-3}$ and $\eta$ are the medians reported for the qubits used. In the fitted model the depolarizing probability is the only free parameter. The curves labeled ``fitted'' in Fig.~\ref{fig:hardware}(a)(b) use the mean of the two fitted values, $1.2\%$.

%==========================================================================
% References are inlined for portability; verify every entry before submission.

\end{document}